%% file: main.tex
\pdfoutput=1
\documentclass[10pt,twocolumn,letterpaper]{article}

\usepackage{preprint}

\input{preamble}

\definecolor{linkblue}{rgb}{0.21,0.49,0.74}
\usepackage[pagebackref,breaklinks,colorlinks,allcolors=linkblue]{hyperref}

\title{StemCue: Editor-Controlled Video-to-Audio Generation\\with Per-Stem Timelines for Film Post-Production}

\author{
Jiu Feng$^{1}$\thanks{Work done during an internship at Netflix.}
\quad Eric Hoehn$^{2}$
\quad Nikola Medic$^{2}$
\quad Luca Corigliano$^{2}$
\quad Mingyuan Zhou$^{1}$
\quad Chao Pan$^{2}$\\
$^{1}$University of Texas at Austin
\qquad
$^{2}$Netflix\\[4pt]
{\normalsize Project page: {\urlstyle{same}\url{https://jiufengsc.github.io/StemCue/}}}
}

\begin{document}
\maketitle
\setlength{\stripsep}{6pt}
\input{fig/teaser}
\input{sec/0_abstract}
\input{sec/1_intro}
\input{sec/2_related}
\input{sec/3_method}
\input{sec/4_protocol}
\input{sec/5_experiments}
\input{sec/6_conclusion}

\end{document}

%% file: preamble.tex
\usepackage{cuted}
\usepackage{caption}
\usepackage{booktabs}
\usepackage{amsmath,amssymb}
\usepackage{xspace}
\usepackage{xcolor}
\usepackage{colortbl}
\usepackage{enumitem}
\usepackage{tikz}

\colorlet{rowhighlight}{black!20}
\definecolor{oursgreen}{RGB}{0,120,50}
\newcommand{\oursbest}[1]{\textcolor{oursgreen}{\textbf{#1}}}
\newcommand{\ourssecond}[1]{\textcolor{oursgreen}{\underline{#1}}}

\DeclareRobustCommand{\mutedicon}{%
  \kern-0.06em
  \tikz[x=1em,y=1em,baseline=0.04em]{%
    \fill (0,0.18) -- (0.23,0.18) -- (0.53,-0.06) -- (0.53,0.78)
      -- (0.23,0.54) -- (0,0.54) -- cycle;
    \draw[line width=0.085em,line cap=round] (0.70,0.20) -- (1.02,0.52)
      (0.70,0.52) -- (1.02,0.20);}\kern0.06em}

\renewcommand{\paragraph}[1]{\par\addvspace{.5em}\noindent\textbf{#1}}

\newcommand{\Lset}{\mathcal{L}}
\newcommand{\Sset}{\mathcal{S}}
\newcommand{\bg}{BG\xspace}
\newcommand{\crowd}{Crowd\xspace}
\newcommand{\fx}{FX\xspace}
\newcommand{\foley}{Foley\xspace}
\newcommand{\stopen}{\mathtt{unspecified}}
\newcommand{\stsilent}{\mathtt{silent}}
\newcommand{\stactive}{\mathtt{active}}

\newcommand{\ours}{StemCue\xspace}
\newcommand{\fostem}{Foley-Omni\textsubscript{stem}\xspace}
\newcommand{\fomix}{Foley-Omni\textsubscript{mix}\xspace}

%% file: fig/teaser.tex
\begin{strip}
\centering
\includegraphics[width=\textwidth]{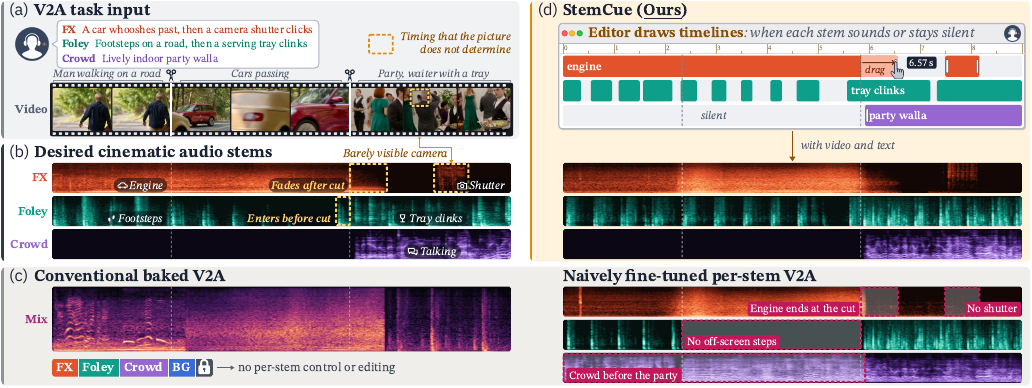}
\captionsetup{hypcap=false}
\captionof{figure}{\textbf{Overview.} (a)~A silent video, in which a man walks down a road, cars pass and the film cuts to a party, and a text prompt for each stem. (b)~The real audio of this clip, delivered as stems, reflects rich editorial intent: its timing is not only determined by the picture. The engine precedes the car and fades after the cut (L-cut), tray clinks enter before it (J-cut), footsteps go on through the car shot, a reverse angle on the same road, and a barely visible camera clicks. (c)~A conventional video-to-audio (V2A) model renders all stems into one track. Fine-tuned on cinematic audio stems, it generates each stem separately but with timing errors (red). (d)~In \ours, the editor draws each stem's timeline, and the generated stems follow it.}
\captionsetup{hypcap=true}
\label{fig:teaser}
\end{strip}

%% file: sec/0_abstract.tex
\begin{abstract}
Sound editors build cinematic sound from separate stems (background ambience, crowd, hard effects and Foley), and when each stem sounds is an editorial decision, not just a property of the picture.
Video-to-audio (V2A) models render one baked track; even when fine-tuned on stems, they lack explicit control over each stem's timing.
A clip offers one visual timing signal while its stems sound at different times, yet every stem receives the same picture and synchronization features and differs only by text.
We present \ours, which generates each requested stem as a separate output under a three-state frame-level timeline (active, silent or unspecified) that the editor draws on a track.
It encodes each timeline to augment the shared synchronization features.
The same model also supports requests without a timeline and uses its no-timeline prediction for timeline guidance to strengthen timing control.
We train on professionally mixed film and series stems and establish a protocol measuring adherence to each stem's requested timeline and fidelity at both the stem and mix levels.
Results show that \ours improves timing and fidelity over a stem-fine-tuned baseline, even when the baseline receives exact intervals as timestamped text.
Its timeline following remains robust even under perturbations.
Beyond individual stems, summing its outputs yields mixes closer in distribution to the real mix than directly generated mixes.
In a user study, raters prefer \ours's stems to those generated without timelines.
\end{abstract}

%% file: sec/1_intro.tex
\section{Introduction}
\label{sec:intro}

Video-to-audio (V2A) generation synthesizes sound for a silent video.
Recent models produce high-fidelity audio synchronized with on-screen events~\cite{cheng2025mmaudio,shan2025hunyuanfoley,klingfoley2025,liu2025thinksound,tao2026foleyomni}, opening opportunities for film and series sound editing.
Post-production delivers sound as separate stems~\cite{dnrv3_2024,avcass2026}, such as background ambience, crowd, hard effects and Foley.
A shot can need several stems, each edited, mixed and timed independently.
This workflow calls for separate outputs, whereas V2A models output a single mixed track~\cite{cheng2025mmaudio,prismaudio2025,tao2026foleyomni}.

When each stem sounds depends not only on the picture but also on editorial decisions.
One shot admits several valid timings (\cref{fig:teaser}b): a sound may start before its source appears or carry over a cut, library effects are placed by the editor, and off-screen sounds are not visible at all~\cite{bordwell2020filmart,yewdall2012practical,moviegen2024}.
Nor can models supply precise timestamps: even given the audio itself, multimodal LLMs (MLLMs), including frontier commercial ones, localize sounds only coarsely~\cite{tagbench2026}.
The best way to obtain each stem's timing is therefore from the editor.

Existing V2A inputs cannot carry this timing for each stem.
Conventional V2A models take no timing input~\cite{cheng2025mmaudio,prismaudio2025,tao2026foleyomni}.
Fine-tuning them on production stems yields separate outputs, yet a clip gives a single visual timing signal while its stems have distinct timings; all stems see the same picture and synchronization features and differ only by text: background sounds during requested silence, and Foley misses requested events (\cref{sec:exp_main}).
Methods that predict a single timeline per video from the picture~\cite{foleycrafter2024,videofoley2024} cannot time the stems separately.
Writing exact intervals into the text in training and testing, as in \emph{``footsteps [1.11, 2.22)''}, improves timing but still leaves substantial errors.

In controllable video generation, text prompts describe a scene but cannot specify frame-level motion, so users direct shots by dragging object trajectories or camera paths with the mouse~\cite{dragnuwa2023,motionprompting2025,motionctrl2024,cameractrl2024,klingmotionbrush2024}.
Likewise, while captions describe what each stem sounds like, the sound editor draws active spans on a track to place off-screen cues, carry sound across a cut or silence background ambience, and can supply timelines only for selected stems or none at all.

To fit professional sound-editing workflows, we bring this form of control to V2A with \ours (\cref{fig:teaser}): each requested stem takes its own frame-level timeline of active, silent and unspecified frames.
A lightweight encoder uses this timeline to augment the shared synchronization features in Foley-Omni~\cite{tao2026foleyomni}.
During training, we randomly leave some timelines unspecified. The same model then also generates stems from the video and caption alone when no timeline is provided, and its prediction without a timeline serves as the reference for timeline guidance, which strengthens timing control.
Unlike baked audio generation, per-stem generation keeps individual sound events isolated rather than blended into a single mix. A perceptual loss in the decoded domain~\cite{berrada2025lpl} therefore aligns each stem at a finer granularity and improves standalone fidelity.

To our knowledge, \ours is the first V2A model with a fine-grained timeline for each stem.
FoleyDirector~\cite{foleydirector2026} steers MMAudio with a script that requires text annotations per 1-s segment for its temporal control, and it fuses on-screen and off-screen sounds into a single track.
SonicVisionLM~\cite{sonicvisionlm2024} synthesizes individual sound events from text and editable timestamps, but its generator does not condition on video features.
FoleyDesigner~\cite{foleydesigner2026} composes event tracks through a multi-agent pipeline with Tree-of-Thought reasoning.
\ours makes editorial timing an explicit conditioning input for each production stem: the editor specifies its active and silent intervals through a frame-level timeline, while video features continue to condition generation.

We extract up to four stems from each of 58.5k clips cut from professionally mixed film and series masters, describe each stem from the silent video and its audio with a frontier MLLM, and derive timelines for training and testing by thresholding the real stems' loudness, with no manual timing annotation.
Audio--visual metrics like the ImageBind score~\cite{imagebind2023} and DeSync~\cite{synchformer2024} score every stem against the same picture, where sources from other stems act as distractors---even ground-truth stems get worse DeSync than generated ones; we therefore score each stem's timing against its request.

On held-out titles, \ours improves fidelity and timing over the same backbone fine-tuned on identical captions, and even over a timing-enhanced baseline trained with exact intervals in text.
It follows timelines closely even when they are shifted, jittered, thinned or coarsened.
Its summed stems are closer in distribution to the real mix than mixes generated directly by three V2A models fine-tuned on our mixes.
Without a timeline, it keeps quality close to the backbone fine-tuned without timelines.
In a user study, raters prefer stems generated from timelines to those generated without.
Our contributions are:
\begin{itemize}[leftmargin=*,itemsep=1pt,topsep=2pt]
\item We formulate stem-wise V2A, in which the sound editor decides when each stem sounds. This gives post-production more flexibility and control.
\item We propose \ours, which generates each requested stem as a separate output conditioned on a three-state frame-level timeline (active, silent or unspecified): one model works both with and without timelines, and its prediction with an unspecified timeline provides the reference for classifier-free-style timeline guidance.
\item We establish an evaluation protocol for stem-wise temporal control on professional film data, pairing request-based timing and stem fidelity with muting and active-span comparisons, edited-timeline perturbations, and summed-mix comparison against single-track V2A.
\item Experiments show improved fidelity and timing over the backbone fine-tuned without timelines and over exact intervals written into text, gains in active-span fidelity and event generation beyond post-generation muting, temporal control under timeline edits, summed stems closer to the real mix than directly generated mixes, and rater preference in a user study.
\end{itemize}

%% file: sec/2_related.tex
\section{Related Work}
\label{sec:related}

\paragraph{Video-to-audio and stem generation.}
V2A models~\cite{cheng2025mmaudio,shan2025hunyuanfoley,klingfoley2025,chen2025multifoley,liu2025thinksound,prismaudio2025,tao2026foleyomni} and joint audio--video generators~\cite{moviegen2024,ltx2_2026,ovi2025} produce high-quality synchronized audio as a single mixed track.
For music, Stemphonic generates stems in separate batch rows with activity conditioning~\cite{stemphonic2026}, and multi-source diffusion generates and separates stems jointly~\cite{msdm2023}.
For video, SELVA generates a source selected by text~\cite{selva2025}, and step-by-step V2A generates one track at a time~\cite{nag2025}.
ReelWave and FoleyDesigner compose film sound with agents~\cite{reelwave2025,foleydesigner2026}; FoleyDesigner outputs one track per sound event, timed from the picture.
Source separation recovers stems from a finished mix~\cite{dnrv3_2024,avcass2026,mmaudiosep2025}.
\ours generates requested production stems from a silent video, each following its own timeline.

\paragraph{Temporal control in audio generation.}
AudioComposer and ControlAudio encode onsets and offsets in text~\cite{audiocomposer2024,controlaudio2025}, and PicoAudio2 in a time-aligned matrix~\cite{picoaudio2_2025}; TCR explicitly routes textual timing to the output time axis in joint audio--video generation~\cite{tcr2026}.
Other temporal controls include binary masks trained on annotated event timestamps~\cite{foleycrafter2024}, loudness, RMS and related curves~\cite{tfoley2024,videofoley2024,folai2024,triergon2024,sketch2sound2024}, controls over part of a clip~\cite{musiccontrolnet2023} and event-level edits~\cite{echofoley2025}.
FoleyCrafter and Video-Foley predict a single control per video from the picture, while SonicVisionLM lets users edit frame-level timing per sound event~\cite{sonicvisionlm2024}.
FoleyDirector~\cite{foleydirector2026} and Spotlighting~\cite{spotlighting2025} address timing when visual cues are insufficient or sources are partly visible.
\ours provides separate production stems with a timeline independent of the content text, at a conditioning resolution of about 42\,ms.
Its timeline distinguishes an explicit request for silence from a stem whose timing is left to the video and text.
Its training timelines come from the stems themselves, without timing annotation.

\paragraph{Evaluating V2A.}
V2A is usually scored with Fr\'echet distance, KL divergence, CLAP similarity, DeSync and ImageBind score~\cite{kilgour2019fad,koutini2022passt,wu2023clap,synchformer2024,imagebind2023}.
These assess fidelity, audio--text similarity or audio--visual alignment; evaluating editorial control also requires compliance with the requested timing, including silence and off-screen sound.
Existing evaluations focus on visible actions~\cite{foleybench2025}, timing on a mixed track~\cite{foleydirector2026,audiotime2024,flatsounds2026}, or the activity of music stems~\cite{stemphonic2026}.
We pair quality metrics with request-based timing scores for each production stem on professional film data (\cref{sec:benchmark}).

%% file: sec/3_method.tex
\section{Method}
\label{sec:method}

\begin{figure*}[t]
\centering
\includegraphics[width=\textwidth]{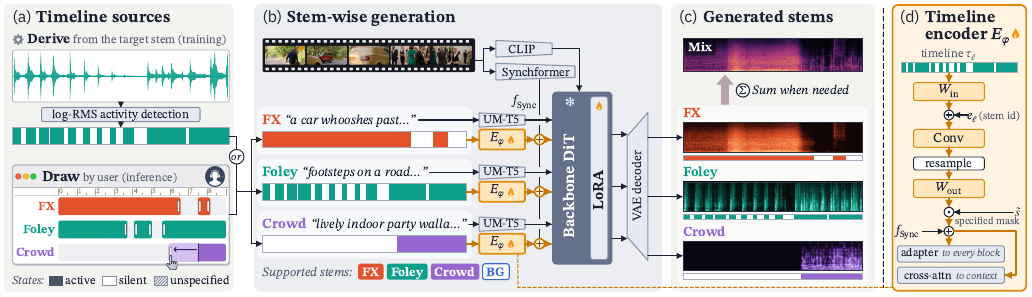}
\caption{\textbf{\ours.} (a)~At inference, the editor draws a timeline; training and evaluation use timelines derived from the target stems. (b)~Each requested stem receives the shared video features alongside its own caption and timeline. The timeline encoder augments that stem's Synchformer features. (c)~Each stem is decoded separately; stems can be summed into a mix. (d)~The encoder resamples to the Synchformer frame rate and masks its output for an unspecified timeline. The augmented features feed both the adapter added in every block and the cross-attention context. \ours supports four stem types; this example requests \fx, \foley and \crowd.}
\label{fig:method}
\end{figure*}

\subsection{Problem formulation}
\label{sec:formulation}

We use four stem types, $\Lset=\{\bg,\crowd,\fx,\foley\}$.
For a clip with silent video $V$, the user requests a subset $\Sset\subseteq\Lset$; each 9\,s clip in our data contains one to four stems.
For each requested stem $\ell$, the user supplies a text description $c_\ell$ and an optional timeline $\tau_\ell$.
The model returns one stem $x_\ell$ for each $\ell\in\Sset$ (\cref{fig:method}), and the mix is $\sum_{\ell\in\Sset}x_\ell$; no mixture or reference audio is available at inference.
The timeline has one entry per audio latent frame, $T=281$ frames for 9\,s (about 32\,ms), and each entry is a pair $(a_j,s_j)$ of an activity value and a specified bit:
\begin{equation}
\tau_{\ell,j}=
\begin{cases}
(0,0) & \stopen\ \text{(inferred from $V, c_\ell$)},\\
(0,1) & \stsilent\ \text{(even if visible)},\\
(1,1) & \stactive\ \text{(even if not visible)}.
\end{cases}
\label{eq:states}
\end{equation}
Active frames let the user request events that the picture does not reveal: an off-screen source, a sound that continues across a cut-away, or a source too small to see.
Silent frames ask for no sound where the picture would suggest it.
Unlike inference timelines drawn by the user, training timelines are derived by thresholding the target stem's loudness, aligning the activity supervision with the waveform.

\subsection{Stem-wise generation}
\label{sec:rows}

We build on Foley-Omni~\cite{tao2026foleyomni}, an open-weight flow-matching diffusion transformer that generates a single mixture.
It uses the frozen 16\,kHz mel VAE of MMAudio~\cite{cheng2025mmaudio}, CLIP features for semantics and Synchformer features for timing~\cite{clip2021,synchformer2024}, and a UM-T5 text encoder~\cite{umt5_2023}.
Foley-Omni uses the Synchformer features twice: an adapter interpolates them to the latent length and adds them to the hidden states of every block, and they also enter the cross-attention context with the text and CLIP features.
The model is trained with conditional flow matching~\cite{lipman2023flow}: with $\mathbf{x}_t=(1-t)\mathbf{x}_0+t\mathbf{x}_1$ between noise $\mathbf{x}_0$ and data $\mathbf{x}_1$ at flow time $t\in[0,1]$, it regresses the velocity $\mathbf{x}_1-\mathbf{x}_0$ with a squared-error loss $\mathcal{L}_{\text{FM}}$.

\ours instead generates each requested stem independently from the shared video features $V$, conditioned on its own text $c_\ell$ and timeline $\tau_\ell$, with target latent $\mathbf{x}_{1,\ell}$ encoded from the isolated stem.
Each caption is wrapped in tags naming its stem type, so the stem type is known even without a timeline.
Because stems do not interact during generation, editing one stem's request does not affect the others.
The user can therefore split the events of one stem type across several requests, each with its own description and timeline, and sum their outputs.
We adapt the frozen backbone with LoRA~\cite{hu2022lora}.

\subsection{Timeline conditioning}
\label{sec:encoder}

\ours reads the timeline as a separate, frame-aligned input (\cref{sec:exp_main},~\cite{tcr2026}).
\label{sec:authoring}%
The user drags the timeline directly on a track in an interactive editor, marking when the stem sounds and when it stays silent. A stem requested without timing receives a fully unspecified timeline.

\ours injects each stem's timeline into the frame-aligned Synchformer features $f_{\text{Sync}}$.
These features are computed from the picture alone by an encoder pretrained on simpler, single-scene YouTube clips with a single mixed soundtrack~\cite{audioset2017,vggsound2020,synchformer2024} rather than complex multi-stem film scenes; moreover, every stem request of a clip receives the same visual timing features---a visible action gives the same timing cues to all four stems, even when only one should sound or an off-screen sound should enter before a cut. For both reasons, we augment $f_{\text{Sync}}$ with the timeline. Because Foley-Omni uses $f_{\text{Sync}}$ along two paths---the per-block additive adapter and the cross-attention context---we augment it upstream (\emph{Sync} route) so that both paths receive the timeline, whereas augmenting only one path leaves the unaugmented visual cues in the other (\cref{sec:exp_ablation}).
While Synchformer stays frozen, the encoder $E_\phi$ maps the pair $(a_j,s_j)$ and the stem type $\ell$ to a timeline feature $\mathbf{z}_\ell$ that augments these shared features:
\begin{equation}
\begin{aligned}
\mathbf{h}_\ell
&=\mathrm{SiLU}\!\left(\mathrm{Conv}_3(W_{\text{in}}[a,s]+e_\ell)\right),\\
\mathbf{z}_\ell
&=\tilde{s}\odot W_{\text{out}}\,\mathrm{Resample}(\mathbf{h}_\ell).
\end{aligned}
\label{eq:encoder}
\end{equation}
where $[a,s]\in\{0,1\}^{T\times2}$ stacks the activity values and specified bits of $\tau_\ell$, $W_{\text{in}}$ is a linear projection, $e_\ell$ is a learned stem-type embedding, $\mathrm{Conv}_3$ is a temporal convolution of width three, $\mathrm{Resample}$ is linear interpolation to the Synchformer sequence length (about 42\,ms per frame), and $\tilde{s}$ is the specified bit resampled to the same length.
$\mathbf{z}_\ell$ is added to the raw $f_{\text{Sync}}$: $W_{\text{out}}$ is initialized to zero, so training starts from the unmodified backbone, and a fully unspecified timeline leaves $f_{\text{Sync}}$ unaugmented, so the model generates the stem from the video and caption alone.

\subsection{Training with unspecified timelines}
\label{sec:training}

To train one model for requests with and without timelines, we independently replace each stem's entire timeline by the fully unspecified one with probability 0.2, retaining its untimed caption and target; the other timelines stay fully specified.
The unspecified state also supplies a learned reference for \emph{timeline guidance}: at early sampling steps, we add $w_\tau\big(\hat{\mathbf{v}}_\ell(\tau_\ell)-\hat{\mathbf{v}}_\ell(\varnothing)\big)$ to the classifier-free-guided velocity, where the two terms are the velocities predicted with the timeline and with the fully unspecified timeline $\varnothing$, and $w_\tau$ is the guidance weight. This improves timing, KL divergence, and CLAP and BEATs similarity (\cref{tab:main}).

\subsection{Perceptual loss for separate stems}
\label{sec:lpl}

Foley-Omni is trained to generate the mix, in which ambience and louder events mask the fine texture of each source.
Separately generated stems are auditioned on their own, so this texture becomes audible.
The flow-matching loss does not directly measure such perceptual detail.
We therefore add the latent perceptual loss (LPL)~\cite{berrada2025lpl}, which compares features of the frozen MMAudio decoder between each stem's predicted clean latent and its target stem.
At flow time $t$, the predicted clean latent of stem $\ell$ is $\hat{\mathbf{x}}_{1,\ell}=\mathbf{x}_{t,\ell}+(1-t)\,\hat{\mathbf{v}}_\ell$, where $\hat{\mathbf{v}}_\ell$ is the predicted velocity, and
\begin{equation}
\mathcal{L}_{\text{LPL}}=\sum_{k=1}^{3}w_k\,\big\|\mathbf{m}_k\odot\big(\bar\psi_k(\hat{\mathbf{x}}_{1,\ell})-\bar\psi_k(\mathbf{x}_{1,\ell})\big)\big\|^2,
\label{eq:lpl}
\end{equation}
where $\bar\psi_k$ is the $k$-th of three decoder feature maps, normalized per channel, $\mathbf{m}_k$ masks outlier features as in LPL, and $w_k$ weights the layers.
As in LPL, the loss applies at low noise levels, where the predicted clean latent is close to the target, and the training loss is $\mathcal{L}_{\text{train}}=\mathcal{L}_{\text{FM}}+\lambda\,\mathcal{L}_{\text{LPL}}$ with weight $\lambda$.

%% file: sec/4_protocol.tex
\section{Data and Evaluation}
\label{sec:benchmark}

\subsection{Data and test set}
\label{sec:testsets}

\paragraph{Data.}
Unlike baked audio tracks, our data consist of 58{,}503 clips of 9\,s cut from professionally mixed film and series masters.
We derive stems from the channels and objects of the Dolby Atmos masters, grouping them by their mixer-assigned names into the four types of \cref{sec:formulation}; dialogue and music are excluded.
Training, validation and testing use 50{,}662, 3{,}613 and 4{,}228 clips from disjoint titles (films or episodes).
Each stem kept in a clip forms one request.
Every request has two descriptions, both written by a frontier MLLM from the silent video and the stem audio: a \emph{caption} without times and \emph{timestamped text} that ties the stem's events to its active intervals, \eg \emph{``footsteps [1.23, 4.56)''}.
Since MLLMs localize sounds only coarsely~\cite{tagbench2026}, we supply the intervals derived from the real stem's timeline to guide the MLLM in annotating each event at its exact timestamps.

\paragraph{Test set.}
The test set is the full test split: 9{,}907 requests (\bg 2{,}528, \foley 3{,}637, \fx 2{,}812, \crowd 930).
Each request carries a \emph{reference timeline} derived from its real stem; as the stems come from finished mixes, this timeline reflects the timing chosen by each title's sound editors.
\Cref{sec:exp_robust} tests timelines that deviate from the real stem.
Public test sets such as AudioCaps~\cite{kim2019audiocaps} and VGGSound~\cite{vggsound2020} target a different task (single-track generation on baked mixes without stems or timelines).

\subsection{Metrics and evaluation protocol}
\label{sec:metrics}

\paragraph{Quality.}
Against the real stem we report the Fr\'echet distance (FD) on PaSST embeddings, the KL divergence of PaSST predictions, and the cosine similarity of CLAP and BEATs audio embeddings~\cite{koutini2022passt,wu2023clap,chen2023beats}, all computed per stem type.
FD$_{\text{avg}}$, KL, CLAP and BEATs average the four stem types weighted by their numbers of requests.
To tie content to the requested timing, we also compute CLAP and BEATs similarity inside the active runs of each request's timeline (\cref{tab:muted}).

\paragraph{Timing.}
We detect activity in generated stems with the same loudness rule used to derive the reference timelines, applied unchanged to frame-wise log-RMS on the 281-frame grid---the union of a global peak-relative threshold and a 1\,s local-window threshold, capturing both dominant and quieter events.
With $J_0$ and $J_1$ the frames of a request that are requested $\stsilent$ and $\stactive$ and $\hat a_j\in\{0,1\}$ the activity of the generated stem at frame $j$, we compute
\begin{equation}
\begin{aligned}
\mathrm{FalseActivity}&=\tfrac{1}{|J_0|}\textstyle\sum_{j\in J_0}\hat a_j,\\
\mathrm{MissedActivity}&=\tfrac{1}{|J_1|}\textstyle\sum_{j\in J_1}(1-\hat a_j)
\end{aligned}
\end{equation}
per request and average them over the requests that contain such frames, following the activity score of Stemphonic~\cite{stemphonic2026} but counting both kinds of error.
For \foley and \fx we also report \emph{Segment F1} on segments, the maximal runs of requested and of generated activity.
A generated segment matches a requested one if its onset is within 100\,ms, as in FlatSounds~\cite{flatsounds2026}, and its offset is within the larger of 100\,ms and 20\% of the requested segment's duration, so ignoring a requested continuation is penalized.
For \crowd we report both rates; for \bg, whose requests are almost all active throughout, we report FalseActivity on the 117 requests with requested-silent frames, which tests whether the stem stops when asked.
All timing metrics compare a stem with its request's timeline, including for models without a timeline input.
We evaluate timing and quality jointly: the timing scores measure when a stem is active, while the quality metrics measure what it contains and penalize a stem that is active at the requested times but has the wrong sound.

\paragraph{Control and composition protocols.}
Three protocols on test requests probe behavior beyond whole-clip reference scoring:
(1)~\emph{Requested-time fidelity} mutes generated stems on requested-silent frames before scoring MissedActivity and quality, separating event synthesis from silence suppression, and scores similarity inside requested active spans (\cref{sec:exp_muted});
(2)~\emph{Edited timelines} supply timelines perturbed away from the real stem and score adherence against the supplied timeline (\cref{sec:exp_robust});
(3)~\emph{Summed-mix evaluation} sums the generated stems of each clip and compares them with mix-fine-tuned single-track V2A relative to the real mix in FD, KL and CLAP (\cref{sec:exp_merged}).

\paragraph{Audio--visual and audio--text scores.}
DeSync~\cite{synchformer2024} and the ImageBind score (IB)~\cite{imagebind2023} compare every stem of a clip with the same picture, although the stems differ in semantics, timing and energy.
On our cinematic data, the ground-truth stems receive an even worse DeSync than every model in \cref{tab:main} on all four stem types.
CLAP audio--text similarity~\cite{wu2023clap} also rates \fostem and \ours above the real stems on all four stem types, although the descriptions were written from the real stems.
We therefore do not use these scores to rank models.

%% file: sec/5_experiments.tex
\section{Experiments}
\label{sec:experiments}

\input{tab/main}

\subsection{Experimental setup}
\label{sec:exp_setup}

\paragraph{Implementation details.}
Except for MMAudio, PrismAudio and FoleyCrafter (below), all models start from the public Foley-Omni checkpoint~\cite{tao2026foleyomni} and are adapted with LoRA.
All models are trained for 36k steps.
Models marked $^\dagger$ report the mean over three training seeds.

\paragraph{Compared models.}
Foley-Omni variants share the backbone, LoRA configuration, sampler and test requests.
Without a timeline, each backbone is fine-tuned either on the mix of all present stems, conditioned on their captions (\textsubscript{mix}), which adapts it to film sound with its single-track output and, asked for one stem, measures how current V2A transfers zero-shot to stems, or on the stems themselves (\textsubscript{stem}), showing what stem data alone achieves.
\ours receives captions and binary (active or silent) timelines through the Sync route and is trained with 20\% fully unspecified timelines (\cref{sec:training}); \cref{tab:main} gives it with and without timeline guidance.
The Foley-Omni stem models of its second block add LPL from step 18k.
We call \fostem + LPL the \emph{baseline}: it shares the backbone, LPL and training data of \ours but receives no timeline.
\Cref{tab:main} also gives the baseline trained and tested with timestamped text instead of captions (\cref{sec:testsets}), adopting the timestamp-in-text paradigm of AudioComposer and ControlAudio~\cite{audiocomposer2024,controlaudio2025}.
We also fine-tune MMAudio and PrismAudio~\cite{prismaudio2025} from their official checkpoints on mixes and stems, each with its own architecture, training objective and sampler, and FoleyCrafter~\cite{foleycrafter2024} from its official checkpoint on the stems with the recipe of the stem baselines, supplying each timeline through its binary timing-mask adapter (FoleyCrafter\textsubscript{stem}).

\subsection{Main results}
\label{sec:exp_main}
\input{tab/muted}

Fine-tuning on the stems instead of the mix brings every backbone closer to the real stems (\cref{tab:main}).
The timeline provides the largest gain in temporal control: \ours reaches a \foley Segment F1 of .779, compared with at most .098 for the no-timeline models.
The results establish three findings:
(1)~\emph{Stems follow their timelines.}
Given the same captions, \ours improves every timing column over the baseline: Segment F1 rises from .145 to .672 on \fx, while \bg FalseActivity falls from .869 to .128.
(2)~\emph{A dedicated timeline gives stronger control than textual timestamps.}
With timestamped text, the baseline receives the exact intervals in its description and reaches a Segment F1 of .173 on \foley and .265 on \fx; \ours reaches .779 and .672 with untimed captions and a separate timeline.
Given the same timelines, \ours achieves higher Segment F1 than FoleyCrafter\textsubscript{stem} on both \foley and \fx, even without timeline guidance.
(3)~\emph{The timeline brings the stems closer to the real ones.}
It lowers FD$_{\text{avg}}$ from 92.43 for the baseline to 78.71 for \ours without timeline guidance, the lowest in \cref{tab:main}.
\ours improves every quality and timing column over both baselines.
The picture complements the caption and the timeline: replacing the video features with those of another show lowers CLAP by .025 and \foley Segment F1 by .038.

On a harder subset of 3{,}757 \foley and \fx test requests, \ours retains a \foley Segment F1 of .747, close to its .779 on the full test set, against .063 for the baseline.

\subsection{Sound fidelity at the requested times}
\label{sec:exp_muted}

Two complementary tests examine how timeline control improves the sound generated at the requested times.

\paragraph{Enforcing requested silence.}

We mute the outputs of the baseline with captions and with timestamped text and of \ours on requested-silent frames (\cref{tab:muted}).

For the baseline, muting removes on average 27\% of the energy of its \foley stems, raises FD$_{\text{avg}}$ from 92.43 to 126.12 and lowers CLAP from .753 to .739. For \ours, the same operation removes just 0.05\% of the \foley energy and further improves FD$_{\text{avg}}$ from 80.97 to 79.37.
With the same muting applied, \ours leads both baselines in every quality and timing column.
It also produces more of the requested activity: its \foley MissedActivity is .069, against .378 and .258 for the two muted baselines.

\paragraph{Comparing requested sound.}
Conversely, we restrict the comparison to the requested active spans and measure the similarity between generated and real stems (\cref{tab:muted}, right). The CLAP gain over the baseline is larger within these spans than on whole clips (.062 versus .032, both averaged over \foley, \fx and \crowd).

Together, these tests show that timeline conditioning improves both the presence of requested events and their similarity to the real stems at the requested times.

\subsection{Robustness to edited timelines}
\label{sec:exp_robust}
\input{fig/robustness}

We perturb the timelines of 500 \foley and 500 \fx test requests in six ways (shifts, boundary jitter, dropped segments, merged gaps, added segments and coarse blocks) at 20 strengths in total; \ours receives the perturbed timeline, and its output is scored against it (\cref{fig:robust}).
At every perturbation strength, with edits changing on average up to 29\% of a timeline's frames on \foley and 22\% on \fx, its timing error stays within .019 of its error with reference timelines (.077 on \foley, .121 on \fx) and far below that of the baseline scored against the same timelines.

\subsection{Summed stems yield better mixes}
\label{sec:exp_merged}

\input{tab/mixgen}

Stem-wise generation also yields a better mix, as each stem is conditioned and synthesized independently with finer-grained detail.
On all 4{,}228 test clips, we sum the stems that \ours and the two baselines of \cref{sec:exp_main} generate for \cref{tab:main} against each backbone's direct mix (\cref{tab:mixgen}).
The summed stems of every model are closer to the real mix than every direct mix in FD, KL and CLAP, and those of \ours are the closest, with an FD of 63.55 against 72.25 for the baseline and 78.49 for the best direct mix.
Asked zero-shot for \fx and \foley as one track, with their captions joined and the union of their timelines, \ours generates a track closer to the real mix than the baseline given the same description (FD 107.42 against 134.96).
Stem-wise generation thus also serves single-track output while keeping every stem editable.

\subsection{Without a timeline}
\label{sec:exp_noharm}

\input{fig/noharm}

With a fully unspecified timeline, \ours infers timing from the video and text (\cref{sec:training}) and reaches a quality and a Segment F1 close to those of the baseline (\cref{fig:noharm}).
Training with 20\% fully unspecified timelines preserves quality with timing input: without timeline guidance, FD$_{\text{avg}}$ is 78.71, against 78.32 with fully specified training.
With a timeline, guidance against the learned unspecified state raises \foley Segment F1 from .600 to .779 (\cref{tab:main}).

\subsection{Ablation}
\label{sec:exp_ablation}

\input{tab/lpl}

\paragraph{Timeline and LPL.}
LPL lowers FD$_{\text{avg}}$ by a similar amount for \fostem and for \ours without timeline guidance, so the timeline's gain is unchanged, and Segment F1 stays within .005 (\cref{tab:lpl}).
LPL lowers FD$_{\text{avg}}$ on every Foley-Omni model trained on stems.

Across four rules for deriving timelines, timeline conditioning improves both stem quality and timing over the no-timeline baseline, with timing scored against each rule's own timelines.

\paragraph{Route.}
Confirming the design choice of \cref{sec:encoder}, augmenting the Synchformer features that feed both paths (Sync) gives the best timing control at the same quality: with 20\% unspecified training, as in \ours, Foley Segment F1 is .609, whereas restricting the augmentation to a single path leaves unaugmented visual cues in the other and drops F1 to .579 with the additive adapter alone and .556 with the cross-attention path alone.

\subsection{User study}
\label{sec:exp_human}
\input{tab/human}

Raters hired through a labeling service compare \ours, given the reference timeline, with Foley-Omni fine-tuned on our data without a timeline.
Three raters judge each request: they see the caption and the video with each stem, and rate on five points which one they would rather keep for the shot.
The study has two settings (\cref{tab:human}): 50 human-provided requests whose captions and timelines were set by a person, as by an editor, and 1{,}000 test requests with their MLLM captions and reference timelines (\cref{sec:testsets}).
Raters prefer \ours on 46 of the 50 human-provided requests, with a mean score of $+1.48$ from $-2$ to $+2$, and on 63\% of the requests with MLLM captions against 27\%.

%% file: tab/main.tex
\begin{table*}[t]
\caption{\textbf{Main results} (9{,}907 test requests).
All rows share the descriptions except the baseline with timestamped text, which writes the intervals into its description.
Quality is computed against the real stem; timing is scored against the timeline of each request, with FA, MA and F1 for FalseActivity, MissedActivity and Segment F1, and FalseActivity only for \bg (\cref{sec:metrics}).
Without a timeline, each backbone is fine-tuned on the mix of all present stems and asked here for one stem (\textsubscript{mix}), or on the stems (\textsubscript{stem}; \cref{sec:exp_setup}). FoleyCrafter\textsubscript{stem} receives the timeline through its timing adapter.
Green bold marks where our model is best in a column, green underline where it is second best. $^\dagger$Mean of three training seeds.}
\label{tab:main}
\centering
\scriptsize
\setlength{\tabcolsep}{2.6pt}
\begin{tabular}{@{}l cccc ccc ccc cc c@{}}
\toprule
& \multicolumn{4}{c}{Quality} & \multicolumn{3}{c}{\foley} & \multicolumn{3}{c}{\fx} & \multicolumn{2}{c}{\crowd} & \bg \\
\cmidrule(lr){2-5}\cmidrule(lr){6-8}\cmidrule(lr){9-11}\cmidrule(lr){12-13}\cmidrule(lr){14-14}
Model & FD$_{\text{avg}}\downarrow$ & KL$\downarrow$ & CLAP$\uparrow$ & BEATs$\uparrow$ & FA$\downarrow$ & MA$\downarrow$ & F1$\uparrow$ & FA$\downarrow$ & MA$\downarrow$ & F1$\uparrow$ & FA$\downarrow$ & MA$\downarrow$ & FA$\downarrow$ \\
\midrule
\multicolumn{14}{@{}l}{\emph{Official recipes, fine-tuned on film mixes or stems}} \\
MMAudio\textsubscript{mix}~\cite{cheng2025mmaudio} & 145.84 & 1.759 & .704 & .657 & \textcolor{black!55}{.771} & \textcolor{black!55}{.180} & \textcolor{black!55}{.063} & \textcolor{black!55}{.833} & \textcolor{black!55}{.112} & \textcolor{black!55}{.109} & \textcolor{black!55}{.973} & \textcolor{black!55}{.012} & \textcolor{black!55}{.950} \\
PrismAudio\textsubscript{mix}~\cite{prismaudio2025} & 144.58 & 1.678 & .701 & .659 & \textcolor{black!55}{.772} & \textcolor{black!55}{.206} & \textcolor{black!55}{.079} & \textcolor{black!55}{.763} & \textcolor{black!55}{.182} & \textcolor{black!55}{.089} & \textcolor{black!55}{.948} & \textcolor{black!55}{.016} & \textcolor{black!55}{.817} \\
\fomix~\cite{tao2026foleyomni} & 159.18 & 1.699 & .697 & .626 & \textcolor{black!55}{.378} & \textcolor{black!55}{.494} & \textcolor{black!55}{.099} & \textcolor{black!55}{.554} & \textcolor{black!55}{.316} & \textcolor{black!55}{.105} & \textcolor{black!55}{.821} & \textcolor{black!55}{.063} & \textcolor{black!55}{.797} \\
MMAudio\textsubscript{stem} & 78.90 & 1.448 & .749 & .678 & .590 & .338 & .084 & .817 & .136 & .113 & .969 & .019 & .958 \\
PrismAudio\textsubscript{stem} & 96.80 & 1.440 & .756 & .691 & .740 & .237 & .081 & .856 & .100 & .133 & .930 & .026 & .913 \\
{\fostem}$^\dagger$ & 94.86 & 1.391 & .752 & .650 & .453 & .404 & .098 & .634 & .239 & .145 & .786 & .065 & .870 \\
FoleyCrafter\textsubscript{stem}~\cite{foleycrafter2024} & 126.55 & 1.611 & .737 & .657 & .737 & .023 & .209 & .823 & .018 & .293 & .821 & .006 & .804 \\
\midrule
\multicolumn{14}{@{}l}{\emph{Fine-tuned on stems with LPL}} \\
{\fostem + LPL (baseline)}$^\dagger$ & 92.43 & 1.385 & .753 & .652 & .452 & .405 & .098 & .634 & .240 & .145 & .786 & .065 & .869 \\
{Baseline, timestamped text}$^\dagger$ & 90.69 & 1.313 & .771 & .676 & .385 & .293 & .173 & .448 & .128 & .265 & .441 & .042 & .340 \\
\rowcolor{rowhighlight} {\ours w/o timeline guidance (ours)}$^\dagger$ & \oursbest{78.71} & \ourssecond{1.312} & \ourssecond{.771} & .679 & \ourssecond{.182} & .099 & \ourssecond{.600} & \ourssecond{.291} & .064 & \ourssecond{.492} & \ourssecond{.289} & .031 & \ourssecond{.236} \\
\rowcolor{rowhighlight} {\ours (ours)}$^\dagger$ & 80.97 & \oursbest{1.292} & \oursbest{.776} & \ourssecond{.681} & \oursbest{.084} & \ourssecond{.069} & \oursbest{.779} & \oursbest{.199} & \ourssecond{.036} & \oursbest{.672} & \oursbest{.121} & .020 & \oursbest{.128} \\
\bottomrule
\multicolumn{14}{@{}l}{\tiny\textcolor{black!55}{Grey: timing of the models fine-tuned on mixes, which learn to generate the mix rather than one stem; given for reference and not ranked.}} \\
\end{tabular}
\end{table*}

%% file: tab/muted.tex
\begin{table*}[t]
\caption{\textbf{Sound content under timeline control} on the test set (9{,}907 requests). \mutedicon: the generated stem is silenced, with 20\,ms fades, on the frames that its timeline requests silent (\cref{sec:exp_muted}); the other rows repeat \cref{tab:main}, where the baseline with timestamped text reads the intervals in its description. Columns as in \cref{tab:main}. Right: similarity on whole clips and requested active spans, averaged over \foley, \fx and \crowd by request count.}
\label{tab:muted}
\centering
\scriptsize
\setlength{\tabcolsep}{2.6pt}
\begin{tabular}{@{}l cccc ccc ccc cc c|cc cc@{}}
\toprule
& \multicolumn{4}{c}{Quality} & \multicolumn{3}{c}{\foley} & \multicolumn{3}{c}{\fx} & \multicolumn{2}{c}{\crowd} & \bg & \multicolumn{2}{c}{CLAP} & \multicolumn{2}{c}{BEATs} \\
\cmidrule(lr){2-5}\cmidrule(lr){6-8}\cmidrule(lr){9-11}\cmidrule(lr){12-13}\cmidrule(lr){14-14}\cmidrule(lr){15-16}\cmidrule(lr){17-18}
Model, output & FD$_{\text{avg}}\downarrow$ & KL$\downarrow$ & CLAP$\uparrow$ & BEATs$\uparrow$ & FA$\downarrow$ & MA$\downarrow$ & F1$\uparrow$ & FA$\downarrow$ & MA$\downarrow$ & F1$\uparrow$ & FA$\downarrow$ & MA$\downarrow$ & FA$\downarrow$ & Whole & Active & Whole & Active \\
\midrule
{Baseline}$^\dagger$ & 92.43 & 1.385 & .753 & .652 & .452 & .405 & .098 & .634 & .240 & .145 & .786 & .065 & .869 & .745 & .692 & .640 & .670 \\
{Baseline\,\mutedicon}$^\dagger$ & 126.12 & 1.422 & .739 & .683 & .131 & .378 & .359 & .114 & .231 & .431 & .270 & .064 & .184 & -- & -- & -- & -- \\
\midrule
{Baseline, timestamped}$^\dagger$ & 90.69 & 1.313 & .771 & .676 & .385 & .293 & .173 & .448 & .128 & .265 & .441 & .042 & .340 & .769 & .735 & .673 & .714 \\
{Baseline, timestamped\,\mutedicon}$^\dagger$ & 99.19 & 1.334 & .763 & .706 & .133 & .258 & .408 & .104 & .116 & .503 & .212 & .042 & .113 & -- & -- & -- & -- \\
\midrule
\rowcolor{rowhighlight} {\ours (ours)}$^\dagger$ & \ourssecond{80.97} & \ourssecond{1.292} & \oursbest{.776} & .681 & \ourssecond{.084} & \ourssecond{.069} & \ourssecond{.779} & .199 & \oursbest{.036} & \ourssecond{.672} & \ourssecond{.121} & \oursbest{.020} & .128 & \oursbest{.777} & \oursbest{.753} & \oursbest{.677} & \oursbest{.727} \\
\rowcolor{rowhighlight} {\ours\,\mutedicon (ours)}$^\dagger$ & \oursbest{79.37} & \oursbest{1.288} & \oursbest{.776} & \oursbest{.713} & \oursbest{.026} & \oursbest{.068} & \oursbest{.835} & \oursbest{.030} & \oursbest{.036} & \oursbest{.766} & \oursbest{.078} & \oursbest{.020} & \oursbest{.047} & -- & -- & -- & -- \\
\bottomrule
\end{tabular}
\end{table*}

%% file: fig/robustness.tex
\begin{figure}[t]
\centering
\includegraphics[width=\linewidth]{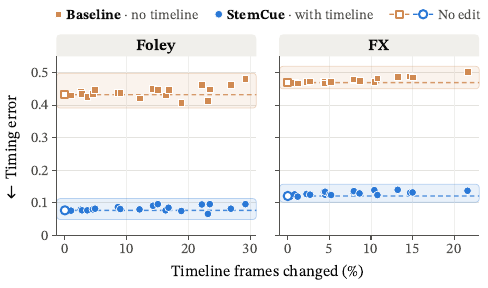}
\caption{\textbf{Following edited timelines.} Timing error$\downarrow$, the mean of FalseActivity and MissedActivity, against the share of frames changed from the reference timeline. Each filled mark is one perturbation at one strength (20 per model and stem), scored against the edited timeline. Open marks and dashed lines: no edit, the reference timeline.
}
\label{fig:robust}
\end{figure}

%% file: tab/mixgen.tex
\begin{table}[t]
\caption{\textbf{Mixes} of the 4{,}228 test clips, compared with the real mix, the sum of the real stems. The direct mixes come from the backbones fine-tuned on the mix (\cref{tab:main}), given the description of all present stems as in training; the summed stems are those of the stem models of \cref{tab:main} trained with LPL (\ours with timelines). CLAP and BEATs are the similarity to the real mix.}
\label{tab:mixgen}
\centering
\scriptsize
\setlength{\tabcolsep}{4pt}
\begin{tabular}{@{}l cccc@{}}
\toprule
Model & FD$\downarrow$ & KL$\downarrow$ & CLAP$\uparrow$ & BEATs$\uparrow$ \\
\midrule
\multicolumn{5}{@{}l}{\emph{Mix generated directly}} \\
\fomix~\cite{tao2026foleyomni} & 80.52 & 1.510 & .749 & .698 \\
MMAudio\textsubscript{mix}~\cite{cheng2025mmaudio} & 78.49 & 1.700 & .738 & .719 \\
PrismAudio\textsubscript{mix}~\cite{prismaudio2025} & 91.72 & 1.552 & .749 & .732 \\
\midrule
\multicolumn{5}{@{}l}{\emph{Stems generated separately, then summed}} \\
{Baseline}$^\dagger$ & 72.25 & 1.388 & .767 & .709 \\
{Baseline, timestamped}$^\dagger$ & 69.92 & 1.332 & .780 & .722 \\
\rowcolor{rowhighlight} {\ours (ours)}$^\dagger$ & \oursbest{63.55} & \oursbest{1.314} & \oursbest{.784} & \ourssecond{.726} \\
\bottomrule
\end{tabular}
\end{table}

%% file: fig/noharm.tex
\begin{figure}[t]
\centering
\includegraphics[width=\linewidth]{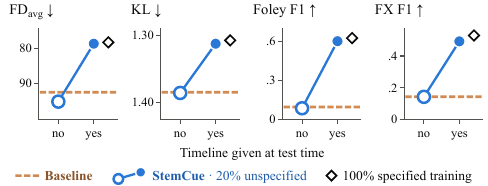}
\caption{\textbf{With and without a timeline.} \ours trained with 20\% unspecified timelines, inferring without a timeline (hollow circles) and with the timeline (filled circles). Diamonds: the same model trained with 100\% specified timelines.}
\label{fig:noharm}
\end{figure}

%% file: tab/lpl.tex
\begin{table}[t]
\caption{\textbf{Timeline and LPL} on the test set. Both models are trained on the same stems and captions, without or with the latent perceptual loss.}
\label{tab:lpl}
\centering
\scriptsize
\setlength{\tabcolsep}{4pt}
\begin{tabular}{@{}l cc cc@{}}
\toprule
& \multicolumn{2}{c}{FD$_{\text{avg}}\downarrow$} & \multicolumn{2}{c}{\foley F1$\uparrow$} \\
\cmidrule(lr){2-3}\cmidrule(lr){4-5}
Model & w/o LPL & + LPL & w/o LPL & + LPL \\
\midrule
{\fostem (no timeline)}$^\dagger$ & 94.86 & 92.43 & .098 & .098 \\
{\ours w/o timeline guidance}$^\dagger$ & \oursbest{80.76} & \oursbest{78.71} & \oursbest{.601} & \oursbest{.600} \\
\bottomrule
\end{tabular}
\end{table}

%% file: tab/human.tex
\begin{table}[t]
\caption{\textbf{User study.} Share of requests whose mean rater score favors \ours, neither model, or Foley-Omni, and the mean score (positive favors \ours).}
\label{tab:human}
\centering
\scriptsize
\setlength{\tabcolsep}{4pt}
\begin{tabular}{@{}ll c ccc c@{}}
\toprule
& & & \multicolumn{3}{c}{Preferred (\% of requests)} & Mean \\
\cmidrule(lr){4-6}
Caption & Timeline & $N$ & \ours & Neither & Foley-Omni & score \\
\midrule
Human & Human & 50 & \oursbest{92} & 0 & 8 & $+1.48$ \\
MLLM & Reference & 1{,}000 & \oursbest{63} & 10 & 27 & $+0.57$ \\
\bottomrule
\end{tabular}
\end{table}

%% file: sec/6_conclusion.tex
\section{Conclusion}
\label{sec:conclusion}

We presented \ours, a V2A model that generates separately editable stems, each with a three-state frame-level timeline (active, silent or unspecified)
that augments the shared synchronization features and gives sound editors direct control over when it sounds, including events the picture does not reveal.
On professionally mixed film and series stems, with timing scored against each request, it improves fidelity and timing over the same backbone without timelines and over exact intervals written into text, improves active-span fidelity and event generation beyond post-generation muting, and follows edited timelines; its summed stems match the real mix more closely than directly generated mixes, and raters prefer its stems in a user study.
Trained with some timelines unspecified, the same model also serves requests without one and supplies the reference for timeline guidance.
Together, these capabilities connect V2A generation to the independent timing, editing and mixing of production stems.

\paragraph{Limitations and future work.}
The current model targets post-production temp-track creation, generating 16\,kHz audio in 9\,s windows.
Higher (48\,kHz) sampling rates, long-form generation and event-level timelines for ordering sounds within a request are natural next steps.